\documentclass[journal]{IEEEtran}
\usepackage{amsmath,amsfonts}
\usepackage{algorithmic}
\usepackage{algorithm}
\usepackage{array}
\usepackage[caption=false,font=normalsize,labelfont=sf,textfont=sf]{subfig}
\usepackage{textcomp}
\usepackage{stfloats}
\usepackage[hyphens]{url}
\usepackage{verbatim}
\usepackage{graphicx}
\usepackage{cite}
\usepackage{makecell}
\usepackage{amssymb}
\usepackage{booktabs}
\usepackage{multirow}
\usepackage{tabularx}
\usepackage{color}
\usepackage{inconsolata}
\usepackage{enumitem}
\graphicspath{{figs/}{./}}

\newcommand{\dataset}{InterChartQA}

\begin{document}

\title{InterChartQA: Benchmarking \\ Multimodal Large Language Models \\ for Interaction-Driven Chart Analysis}

\author{Wenjia Hua, 
        Shiqiang Hong, 
        Jiaping Li, 
        Qianxi Xu, \\
        Haozhe Feng, 
        Danqing Huang, 
        Biao Zhu, 
        Fan Lei, and 
        Yuxin Ma%
\thanks{Wenjia Hua, Shiqiang Hong, Jiaping Li, Qianxi Xu, and Yuxin Ma are with Southern University of Science and Technology (e-mail: \{huawj2023, 12432738, lijp2024, 12532613\}@mail.sustech.edu.cn; mayx@sustech.edu.cn).}%
\thanks{Haozhe Feng and Danqing Huang are with Tencent Inc. (e-mail: fenghaozhe1996@gmail.com; daisyqhuang@tencent.com).}%
\thanks{Biao Zhu is with Hangzhou Research Institute of AI and Holographic Technology (e-mail: arthurbzhu@gmail.com).}%
\thanks{Fan Lei is with University of Waterloo (e-mail: fan.lei@uwaterloo.ca).}%
}

\markboth{Preprint}{Hua \MakeLowercase{\textit{et al.}}: InterChartQA}
\maketitle

\begin{abstract}
Interaction enables analysts to acquire evidence from changing chart states. Evaluating whether multimodal large language models (MLLMs) can do the same requires executable charts, exact reference answers, and control over the initial view and the interaction pathway. We introduce InterChartQA, a benchmark framework for interaction-driven chart analysis that meets these requirements by generating data, executable charts, and grounded questions from a single specification. A construction pipeline, guided by a four-dimensional design space of chart types, interaction actions, interaction intents, and question types, turns human-reviewed specifications into a released dataset of 4,908 Items with computed reference answers. An evaluation protocol compares structured tool calling and coordinate-based mouse simulation under paired full-view and restricted-view initial states. Across six MLLMs, overall accuracy remains below half, structured tool calling consistently outperforms mouse simulation, and restricted-view initial states lower accuracy in every setting. These results inform the design of visualization agents.
\end{abstract}


\section{Introduction}

\IEEEPARstart{I}{nteraction} is central to chart-based data exploration. Visualization research characterizes interaction through users' analytical goals and the evolving views in which data are examined~\cite{yiDeeperUnderstandingRole2007,heerInteractiveDynamicsVisual2012}. A tooltip reveals precise values, filtering isolates a relevant subset, and zooming exposes local structure. These operations determine what evidence is available and how it can be interpreted. Successful interaction-driven analysis therefore requires selecting useful operations and reasoning over the resulting chart states.

As multimodal large language models (MLLMs) are increasingly deployed as data-analysis agents, evaluating their ability to acquire and interpret chart evidence becomes critical. Benchmarks such as ChartQA and ChartQAPro~\cite{masryChartQABenchmarkQuestion2022,masryChartQAProMoreDiverse2025}, ChartBench~\cite{xuChartBenchBenchmarkComplex2024}, and CharXiv~\cite{wangCharXivChartingGaps2024} have advanced the evaluation of chart understanding. These benchmarks assess models on static inputs. Interactive analysis requires models to identify missing evidence, select an interaction to expose it, and judge whether the resulting view answers the question. Static inputs leave all three abilities untested.

Benchmarking interaction-driven analysis therefore requires executable charts that support evidence acquisition through interaction, reference answers that are known exactly, and the ability to vary the initial view and the interaction pathway while holding the question and answer fixed. DashboardQA~\cite{karthaDashboardQABenchmarkingMultimodal2025} and ChartAct~\cite{huangChartActBenchmarkDynamic2026} move evaluation onto interactive charts by collecting real dashboards and web charts. \dataset{} complements these benchmarks through reusable generation specifications that support controlled variation across chart types, initial views, and interaction interfaces.

\begin{figure}[t]
  \centering
  \includegraphics[width=\columnwidth, alt={Overview of \dataset{}}]{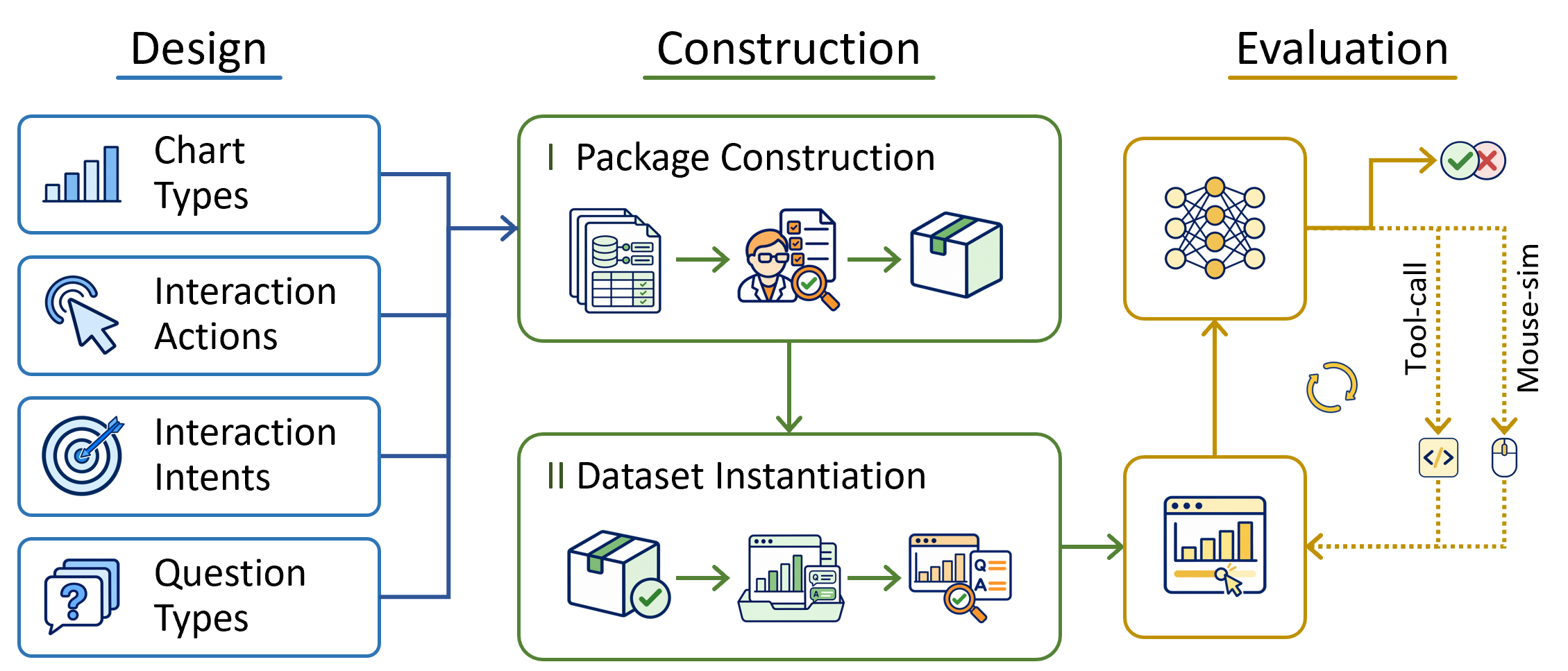}
  \abovecaptionskip=5pt
  \caption{Overview of \dataset{}. \textbf{Design Space} organizes chart types, interaction actions, interaction intents, and question types to guide benchmark construction. In the \textbf{Construction Pipeline}, Phase I develops reusable Packages from human-reviewed Themes and validates them before instantiation. Phase II generates executable charts paired with grounded QA pairs, then checks the resulting Items. \textbf{Evaluation Protocol} assesses MLLMs in a multi-turn interaction loop through either the structured tool-calling pathway or the coordinate-based mouse-simulation pathway, scoring final answers against reference answers.}
  \label{fig:overall_overview}
  \vspace{-10pt}
\end{figure}

We meet these requirements by generating the benchmark. \textbf{\dataset{}} comprises a construction pipeline guided by a design space, an execution-based evaluation protocol, and the dataset the pipeline yields (Figure~\ref{fig:overall_overview}). Because the data, interactive chart, and questions come from a single specification, every reference answer is computed from the generated data, and the same question can be posed under another initial view or interaction pathway with its answer unchanged.

The design space, drawn from visualization interaction theory~\cite{gotzCharacterizingUsersVisual2009,rothEmpiricallyDerivedTaxonomy2013,yiDeeperUnderstandingRole2007}, organizes 12 chart types, five interaction actions, and five interaction intents as the operands, operators, and objectives of interaction, and coverage follows the specification. In this space, each human-reviewed Theme specifies a plausible first impression, the hidden structure that overturns it, and the interaction that exposes it. Coordinated data, chart, and question templates realize each Theme as executable charts. Each chart is rendered under paired full-view and restricted-view initial states that share data, questions, and reference answers, and a final item-level audit removes Items whose evidence cannot be observed or reached. The evaluation protocol then runs each Item through two interaction pathways. Under structured tool calling, the model names what it wants to act on, for example, a legend entry to toggle or a series to hover, and the chart executes the operation. Under coordinate-based mouse simulation, the model supplies screen coordinates for each action and must first locate the target in the rendered image. Both pathways run under matched settings, and the interaction traces are recorded.

We instantiate \dataset{} with 4,908 Items and evaluate six MLLMs in both pathways. Structured tool calling outperforms mouse simulation for every model, yet overall accuracy remains below half in every setting, and restricted-view initial states lower accuracy in every model--pathway combination. Verification and Derived Reasoning questions achieve the highest accuracy in all 12 model--pathway settings, while Retrieval and Local Analysis and Comparison and Pattern Analysis questions have lower accuracy. These findings point to interaction-aware training, evaluation over intermediate chart states, and spatial grounding as directions for visualization agents. Our contributions are as follows:

\begin{itemize}[leftmargin=*]
\item A generation-based construction method that produces data, executable charts, and grounded questions from human-reviewed analytical specifications, guided by a design space drawn from visualization interaction theory.
\item A dataset of 4,908 Items, each pairing a question with an executable chart in a specified initial state, checked through human review, programmatic validation, and a final item-level audit.
\item An execution-based evaluation protocol that tests every question under paired initial states and two interaction pathways, structured tool calling and coordinate-based mouse simulation, with matched settings and recorded traces.
\item An evaluation of six MLLMs that compares performance across interaction pathways, initial states, and question categories and examines representative failures, with implications for the design of visualization agents.
\end{itemize}

\section{Related Work}

\begin{figure*}[!t]
  \centering
  \includegraphics[width=\linewidth, alt={Representative example from \dataset{}}]{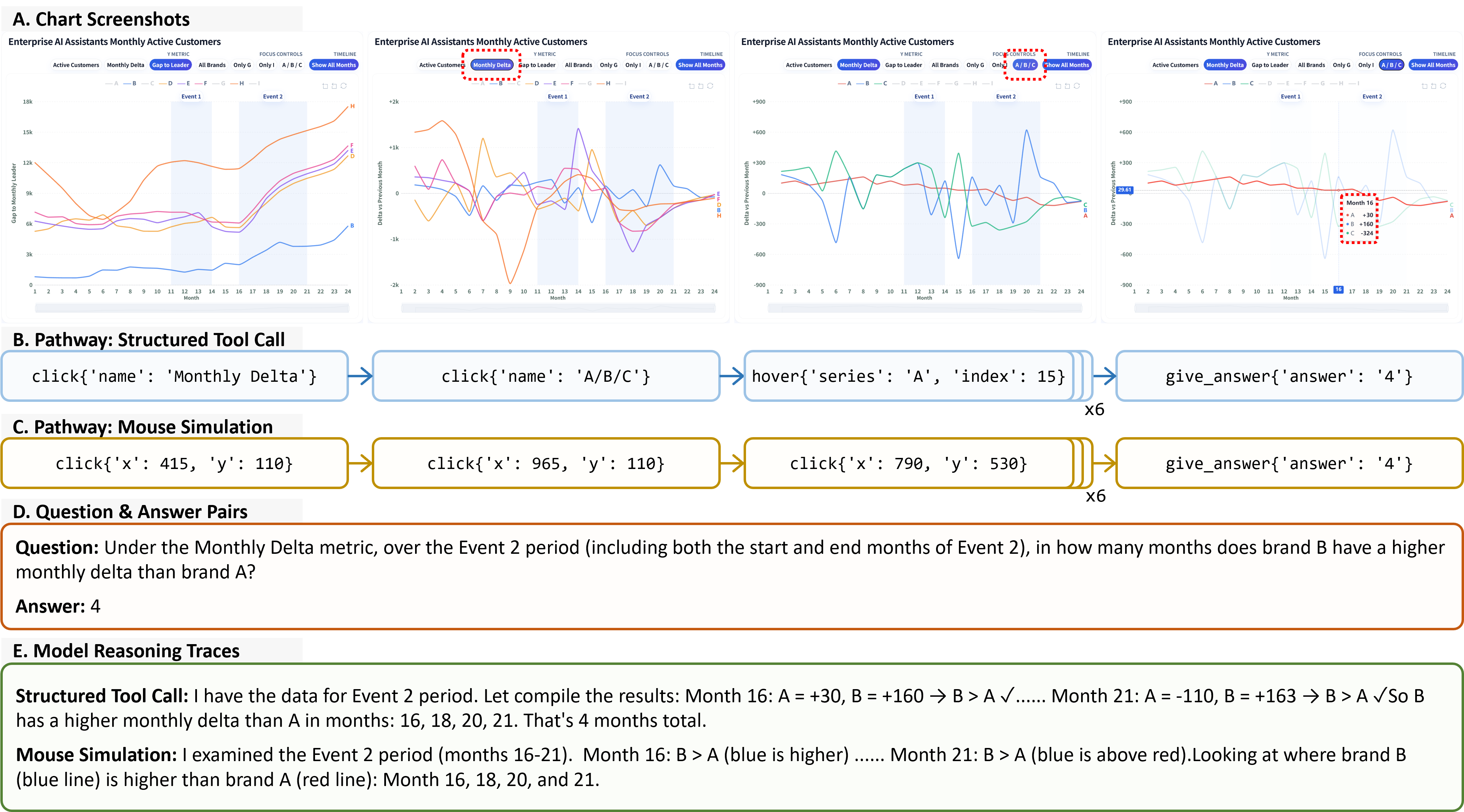}
  \abovecaptionskip=5pt
  \caption{A representative example from \dataset{} showing how an MLLM interacts with an executable chart under the two interaction pathways. (A) Four chart screenshots captured at key interaction stages, reflecting how the chart view changes as the model issues interaction actions. Selected UI controls are enlarged for legibility, with the shown coordinates adjusted accordingly. (B) Under the structured tool-calling pathway, the model selects a metric, toggles a data subset, and hovers over a target point using abstract interaction tools. (C) Under the coordinate-based mouse-simulation pathway, the model addresses the same question through coordinate-based click events, requiring explicit spatial grounding of the interaction targets. (D) The benchmark question and its reference answer. (E) The model's final reasoning trace and submitted answer at the last interaction turn. In both pathways, the model observes rendered screenshots and issues step-by-step actions, while facing different interface and spatial grounding demands.}
  \label{fig:teaser}
\end{figure*}

\subsection{Interaction in Visualization}

Visualization research has long described interaction in terms of user intent, analytic goals, and view dynamics rather than isolated interface events. Amar et al.~characterize low-level analytic activities~\cite{amarLowLevelComponentsAnalytic2005}. Yi et al.~organize interaction by user intent~\cite{yiDeeperUnderstandingRole2007}. Heer and Shneiderman discuss interaction as a dynamic process for visual analysis~\cite{heerInteractiveDynamicsVisual2012}. Brehmer and Munzner further distinguish task ends from means in a multilevel typology~\cite{brehmerMultilevelTypologyAbstract2013}. These frameworks provide the main conceptual background for describing interaction in visualization.

Recent systems continue this discussion from the perspective of interaction design and authoring. Athanor studies how natural language can be used to author action-modification-based interactions on static visualizations~\cite{liuAthanorAuthoringAction2026}. This line is adjacent to our setting, but focuses on interaction authoring rather than evaluating model-driven chart analysis in executable interactive environments.

\subsection{Multimodal Chart Understanding Models}

Chart-specific multimodal models have developed from structured intermediate representations toward broader instruction-following systems for chart reasoning. DePlot translates charts into linearized tables for downstream reasoning~\cite{liuDePlotOneshotVisual2023}. MatCha and UniChart place more emphasis on chart structure through chart derendering and chart-specific pretraining~\cite{liuMatChaEnhancingVisual2023,masryUniChartUniversalVisionlanguage2023}. These models established a strong foundation for chart-specific perception and reasoning.

Subsequent work moved further toward instruction tuning and more realistic chart inputs. ChartInstruct and ChartAssistant extend chart understanding to broader instruction-following settings~\cite{masryChartInstructInstruction2024,mengChartAssistantUniversalChart2024}. ChartGemma further targets chart reasoning in the wild~\cite{masryChartGemmaVisual2024}. These models extend chart understanding beyond narrowly defined QA tasks.

Recent work has also explored stronger reasoning mechanisms and broader chart coverage. VProChart combines visual perception alignment with programmatic solution reasoning~\cite{huangVProChartAnsweringChart2025}. ChartX and ChartVLM study more complicated chart reasoning with a larger benchmark-model pair~\cite{xiaChartXChartVLMVersatile2025}. Other work investigates how chart reasoning ability can be transferred from LLMs to MLLMs through distillation~\cite{heDistillVisualChart2025}. More recently, ChartAgent and CharTool explore tool-augmented chart reasoning, extending model inference with external visual or computational operations~\cite{kaurChartAgentMultimodalAgent2026,zhangCharToolToolIntegratedVisual2026}. These studies further expand the methodological space of chart understanding models.

\subsection{Chart Benchmarks and Construction}

Early chart benchmarks rely on synthetic or programmatic pipelines. FigureQA and DVQA use controlled chart generation with fixed question formats~\cite{kahouFigureQAAnnotatedFigure2018a,kafleDVQAUnderstandingData2018}, and PlotQA extends this to scientific plots~\cite{methaniPlotQAReasoningScientific2020}. Later work broadens annotation styles under the same static-input setting: ChartQA introduces human-written questions~\cite{masryChartQABenchmarkQuestion2022}, OpenCQA moves toward open-ended answers~\cite{kantharajOpenCQAOpenended2022}, Chart-to-Text and VisText extend output to chart summarization~\cite{kantharajCharttoTextLargescale2022,tangVisTextBenchmark2023}, and RealCQA studies logic-oriented QA on scientific charts~\cite{ahmedRealCQAScientificChart2023}.

Recent benchmarks emphasize realistic data sources and more challenging settings. ChartBench and CharXiv use realistic chart collections with harder questions~\cite{xuChartBenchBenchmarkComplex2024,wangCharXivChartingGaps2024}. InfoChartQA targets infographic charts~\cite{xieInfoChartQABenchmarkMultimodal2025a}. ChartCheck and ChartInsights examine fact verification and low-level understanding~\cite{akhtarChartCheckExplainable2024,wuChartInsightsEvaluating2024}. EncQA organizes evaluation around visual encodings and analytic tasks~\cite{mukherjeeEncQABenchmarkingVisionlanguage2025}. At larger scale, Omni-Chart-600K broadens chart taxonomies~\cite{wangOmnichart600KComprehensiveDataset2025}, EvoChart combines benchmarking with self-training-based data expansion~\cite{huangEvoChartBenchmarkSelftraining2025}, and ChartVerse scales reliable chart reasoning data through programmatic synthesis~\cite{liuChartVerseScalingChart2026}. ChartQAPro and ChartMind expand chart sources and question forms~\cite{masryChartQAProMoreDiverse2025,weiChartMindComprehensiveBenchmark2025}, and WikiMixQA and MultiChartQA extend reasoning to mixed table-chart and multi-chart settings~\cite{foroutanWikiMixQAMultimodalBenchmark2025a,zhuMultiChartQABenchmarkingVisionlanguage2025}. All of these benchmarks evaluate models on static inputs.

A parallel line of work develops execution-based evaluation environments. WebArena~\cite{zhouWebArenaRealisticWeb2023}, VisualWebArena~\cite{kohVisualWebArenaEvaluating2024}, and OSWorld~\cite{xieOSWorldBenchmarkingMultimodal2024} demonstrate the value of testing models through live interaction, but target general web or desktop environments rather than chart analysis. More closely related to our setting, DashboardQA evaluates agents on collected interactive dashboards~\cite{karthaDashboardQABenchmarkingMultimodal2025}, while ChartAct evaluates dynamic chart understanding using interactive charts collected from real websites~\cite{huangChartActBenchmarkDynamic2026}. \dataset{} complements these collection-based benchmarks with a generation-based approach that provides explicit control across chart types, interaction actions, and interaction intents. It further compares structured tool calling with coordinate-based mouse simulation to examine different interaction demands.

\section{Design Space}
\label{sec:design_space}

To construct a controlled benchmark for interactive chart analysis, we first define the scope of interactions that the benchmark covers. We focus on single-chart interactions driven by analytical intent, meaning operations performed on one chart to support a specific analytical goal. We do not address cross-view coordination or broader interface navigation. Within this scope, we further require that each interaction be executable, that its effect on chart state be observable, and that the resulting outcome be automatically verifiable. These requirements ensure that every benchmark case can be constructed, executed, and scored without manual intervention.

Designing this space requires accounting for how MLLMs actually interact with executable charts. Specifically, an MLLM operates in a discrete, multi-turn loop (Figure~\ref{fig:teaser}). At each turn, the model uses the question, recent screenshots, and any textual interaction history to choose an action or submit an answer (Figure~\ref{fig:teaser}A--E). It has no access to the chart data or source code. In practice, multimodal agents act on charts through two interfaces. In structured tool calling, the model invokes chart-level operations by semantic target---for example, switching to the Monthly Delta metric, isolating brands A/B/C, and inspecting monthly values via tooltips (Figure~\ref{fig:teaser}B). In coordinate-based mouse simulation, the model achieves the same state transitions through pixel-level pointer events, requiring it to locate each control or mark in the image first (Figure~\ref{fig:teaser}C). Grounding our design space in this interaction process therefore requires separating the executable mechanisms that change chart state across both interfaces from the analytical goals those state changes serve.

\begin{figure*}[t]
  \vspace{-10pt}
  \centering
  \includegraphics[width=\linewidth, alt={Chart types, interaction actions, interaction intents, and question types in \dataset{}.}]{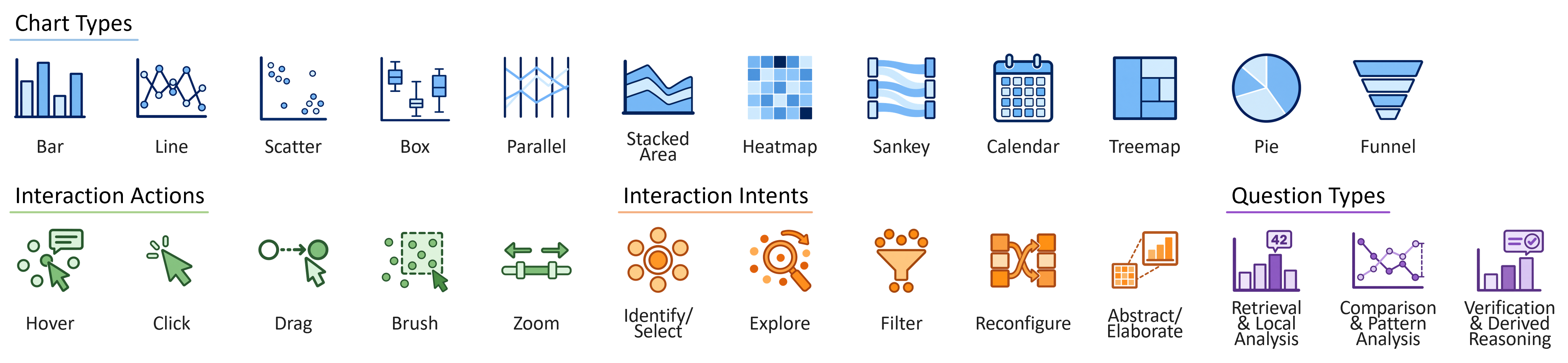}
  \abovecaptionskip=5pt
  \caption{
    Design space of \dataset{} across four dimensions. Chart types define the structures that interaction acts upon, interaction actions are the operator-level primitives a chart exposes, interaction intents describe an interaction's analytical purpose, and question types characterize the analytical task each question poses.
  }
  \label{fig:design_space}
  \vspace{-10pt}
\end{figure*}

Prior work describes interaction in visualization at several levels of granularity. Gotz and Zhou distinguish low-level events, such as individual pointer inputs, from semantically meaningful actions, which in turn serve higher-level sub-tasks and tasks~\cite{gotzCharacterizingUsersVisual2009}. Roth's taxonomy of interaction primitives similarly separates operators (how an interaction is performed) from objectives (why it is performed) and operands (what it acts upon)~\cite{rothEmpiricallyDerivedTaxonomy2013}, mirroring the what-why-how structure of Brehmer and Munzner's task typology~\cite{brehmerMultilevelTypologyAbstract2013}. We align this layered view with MLLM execution to position each dimension of \dataset{}. Chart types are the operands on which interaction acts. Interaction actions are operator-level primitives, the meaningful operations a chart exposes, which structured tool calling invokes directly and mouse simulation realizes through event-level pointer inputs (Section~\ref{sec:evaluation_protocol}). Interaction intents are objective-level categories that describe the purpose an interaction serves, following Yi et al.'s intent-oriented taxonomy~\cite{yiDeeperUnderstandingRole2007}. These three dimensions specify the interactive chart cases we instantiate, and each question additionally carries a question type that characterizes the analytical task the interaction supports, grounded in the low-level analytic task vocabulary of Amar et al.~\cite{amarLowLevelComponentsAnalytic2005} (Section~\ref{sec:question_types}); Figure~\ref{fig:design_space} summarizes all four dimensions.

\subsection{Chart Types}
\label{sec:chart_types}

Chart type provides the structural basis for the interactive chart instances in \dataset{}. It determines how data are visually encoded, which elements can be manipulated, and which interaction outcomes are observable. We identify candidate chart types by reviewing representative web-based visualization systems, including D$^3$, Vega-Lite, and Apache ECharts~\cite{bostockD3DataDrivenDocuments2011,satyanarayanVegaLiteGrammarInteractive2017,liEChartsDeclarativeFramework2018}, and retain those that can be reliably instantiated as executable single-chart views and support meaningful interactions within our scope. The 12 retained chart types are bar charts, line charts, scatter plots, box plots, parallel coordinates, stacked area charts, heatmaps, Sankey diagrams, calendar charts, treemaps, pie charts, and funnel charts. Because the operators a chart exposes depend on its structure, chart type also constrains which actions and intents can be instantiated on it (Sections~\ref{sec:interaction_actions} and~\ref{sec:interaction_intents}).

\subsection{Interaction Actions}
\label{sec:interaction_actions}

The interactions supported in \dataset{} fall into five action categories, which we call Hover, Click, Zoom, Brush, and Drag. We define these categories at the operator level in Roth's sense~\cite{rothEmpiricallyDerivedTaxonomy2013}, which corresponds to the action level of Gotz and Zhou~\cite{gotzCharacterizingUsersVisual2009}. Each corresponds to a distinct interaction component exposed by the chart library, changes chart state in a distinct and observable way, and maps to dedicated callable tools in the structured tool-calling pathway (Section~\ref{sec:interaction_pathways}). We derive these five categories from the executable mechanisms shared across the two MLLM pathways: each maps to a callable chart operation under structured tool calling and to pointer inputs on marks or controls under mouse simulation, keeping every action executable and verifiable. Higher-level operations such as filtering, sorting, or value inspection are modeled as interaction intents (Section~\ref{sec:interaction_intents}) that models realize through these five primitives (Figure~\ref{fig:teaser}B--C).

At the event level~\cite{gotzCharacterizingUsersVisual2009}, the five actions differ in complexity. Hover and Click each map to a single pointer event. Zoom, Brush, and Drag are composite, and each is realized through a press, move, and release sequence on a different target. Zoom drags a range slider or an axis region and changes the visible data range, Brush drags an interval or rectangle over marks and produces a selection, and Drag moves an interactive element and repositions it. Each effect calls for different follow-up reasoning, so the benchmark keeps them as separate actions. The evaluation protocol exposes both levels. The structured tool-calling pathway lets a model invoke actions directly, and the mouse-simulation pathway requires event-level input (Section~\ref{sec:interaction_pathways}).

The five actions play the following roles in the benchmark:
\begin{itemize}[leftmargin=*]
    \item \textbf{Hover} reveals details on demand, most commonly through tooltips, without changing the persistent chart state.
    \item \textbf{Click} selects or highlights marks, toggles legend entries, or activates chart-associated controls, producing a persistent local state change.
    \item \textbf{Zoom} changes the visible scale or data range of a chart.
    \item \textbf{Brush} selects a continuous data region for inspection.
    \item \textbf{Drag} moves or adjusts an interactive element, such as a handle, node, or axis, supporting structural rearrangement in some charts.
\end{itemize}

\subsection{Interaction Intents}
\label{sec:interaction_intents}

Interaction actions describe how an interaction is carried out, and interaction intents describe why. We adapt five categories from the taxonomy of Yi et al.~\cite{yiDeeperUnderstandingRole2007} and label them Identify/Select, Explore, Filter, Reconfigure, and Abstract/Elaborate. Yi et al.\ characterize these as categories of user intent behind interaction techniques, and we use them in that sense. An intent names the purpose of the required interaction. The question itself is characterized separately by its question type (Section~\ref{sec:question_types}). We exclude Encode, which concerns changing the visual representation and falls outside our interaction scope, and do not treat Connect as a separate benchmark intent. 

\begin{itemize}[leftmargin=*]
    \item \textbf{Identify/Select} refers to locating or isolating items of interest.
    \item \textbf{Explore} refers to inspecting regions, states, or subsets of data.
    \item \textbf{Filter} refers to conditionally showing or restricting a data subset.
    \item \textbf{Reconfigure} refers to changing the arrangement or organization of visual elements to support a different analytical view.
    \item \textbf{Abstract/Elaborate} refers to shifting between overview and detail, such as revealing precise values or changing the level of visible detail.
\end{itemize}

Intents and actions are not in one-to-one correspondence. The same action may serve different intents depending on chart structure and question context. A click may support Identify/Select in one case and Filter in another, and a zoom may serve Explore or Abstract/Elaborate depending on the question being asked.

\begin{figure*}[t]
  \vspace{-10pt}
  \centering
  \includegraphics[width=\linewidth, alt={Pipeline Overview}]{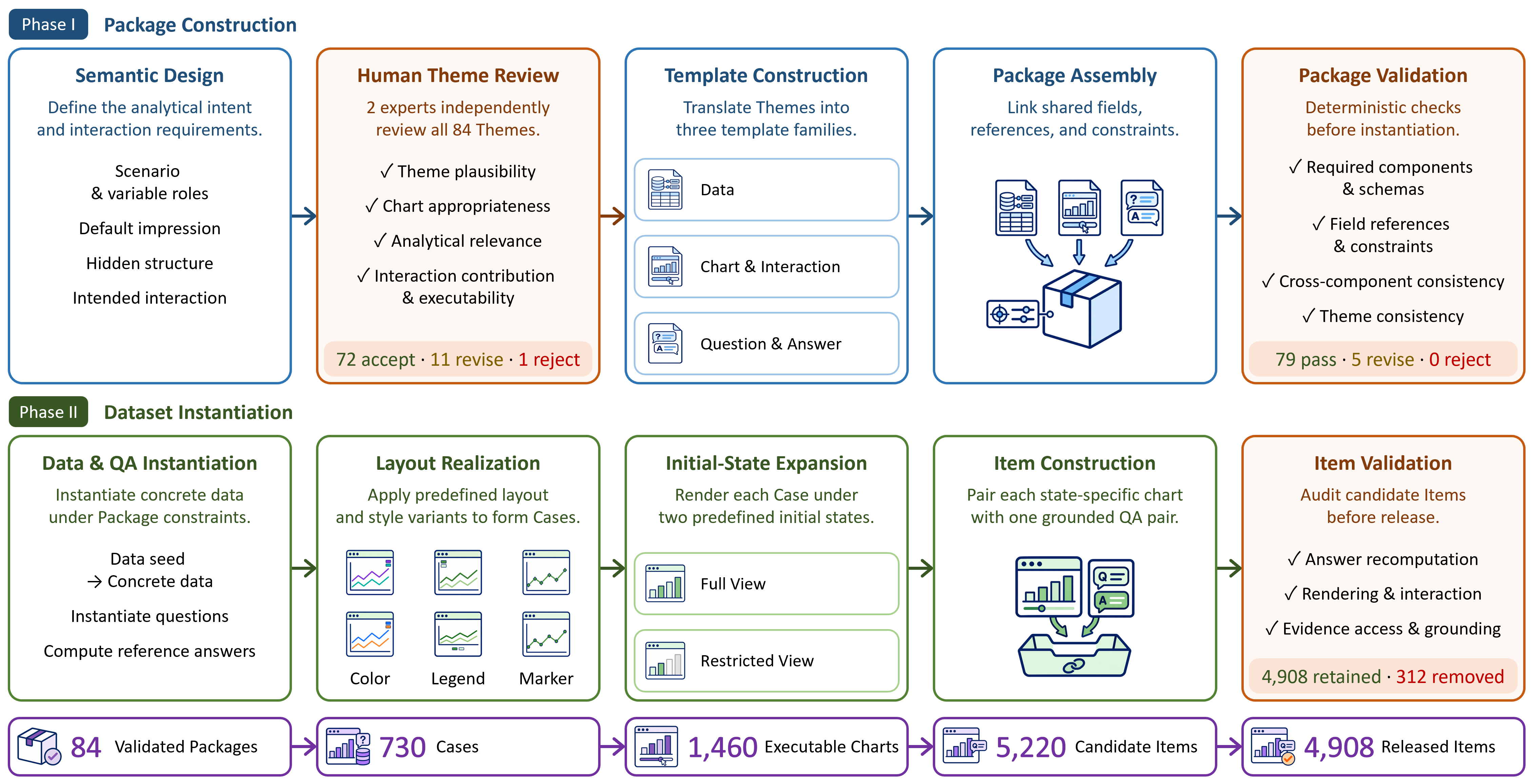}
  \abovecaptionskip=5pt
  \caption{The two-phase construction pipeline of \dataset{}. \textbf{Phase I} develops human-reviewed Themes into three template families and assembles them into reusable Packages. \textbf{Phase II} instantiates data, generates QA pairs, applies layout and style variants, and expands Cases into two initial states before Item construction and validation. Themes flagged during review are revised or rewritten, whereas flagged Packages are revised before re-validation. Starting from 84 validated Packages, the final item-level audit retains 4,908 Items for the released benchmark.}
  \label{fig:benchmark_construction_pipeline}
  \vspace{-10pt}
\end{figure*}

\subsection{Question Types}
\label{sec:question_types}

The three dimensions above define what a benchmark case supports, and question types characterize the analytical requirements of each question. We organize the released Items into three parallel analytical categories:

\begin{itemize}[leftmargin=*]
    \item \textbf{Retrieval and Local Analysis (RLA)} asks for values, extrema, ranks, proportions, or counts obtained or verified through targeted interaction.
    \item \textbf{Comparison and Pattern Analysis (CPA)} asks for cross-entity comparisons, trends, window-based analysis, outliers, or pattern synthesis over a revealed subset or range.
    \item \textbf{Verification and Derived Reasoning (VDR)} asks whether a stated claim holds, whether an apparent ranking reverses, whether an aggregate masks a local pattern, or what value follows from a multi-step derivation, all against evidence that interaction reveals.
\end{itemize}

These types build on the low-level analytic task vocabulary of Amar et al.~\cite{amarLowLevelComponentsAnalytic2005} (retrieve value, find extremum, sort, compute derived value, correlate, find anomalies).
Retrieval questions correspond to single-target tasks. Comparison questions correspond to multi-target and pattern tasks. Verification questions extend this vocabulary toward the hypothesis-verification end of Brehmer and Munzner's typology~\cite{brehmerMultilevelTypologyAbstract2013}, where the analyst confirms or refutes a stated claim.

\section{Benchmark Construction}

\subsection{Overview}

The construction of \dataset{} proceeds in two phases, as summarized in Figure~\ref{fig:benchmark_construction_pipeline}.
\textbf{Phase I: Package Construction} develops analytical Themes and transforms them into reusable Packages through semantic design and review, template construction, package assembly and validation.
\textbf{Phase II: Dataset Instantiation} uses the validated Packages to generate concrete Cases and evaluation-ready Items.
This separation allows the analytical intent and interaction requirements to be reviewed before large-scale dataset instantiation.

The pipeline progresses from analytical intent to reusable generation specifications, concrete interactive Cases, and evaluation Items. 
\begin{itemize}[leftmargin=*, itemsep=0pt, parsep=0pt, topsep=0pt]
  \item A \textbf{Theme} defines the analytical situation to be tested, including the interpretation that interaction is expected to reveal. 
  \item A \textbf{Package} implements a Theme as a reusable specification for generating data, interactive charts, and grounded QA pairs. 
  \item A \textbf{Case} is one concrete realization of a Package, with generated data, a selected layout, available interactions, and grounded QA content. 
  \item Each Case produces multiple \textbf{Items}, where each Item is an independent MLLM test pairing a specified initial state with one grounded QA pair.
\end{itemize}

Unlike static chart QA samples, all \dataset{} Items are evaluated in executable interactive chart environments rather than static chart images. Target questions are designed so that interaction reveals, isolates, or refines task-relevant evidence, such as precise values, filtered subsets, or state-dependent patterns. 
The initial view may still contain partial visual cues, but interaction provides a more direct and reliable basis for answering the question. We establish this interaction role through both Theme-level review of interaction contribution and empirical controls comparing visible-evidence, single-turn, and paired initial-state settings (Section~\ref{sec:results}). The 84 reviewed Themes yielded 84 validated Packages. After final validation, the release contains 730 Cases and 4,908 Items.

Human review is concentrated in Phase I, where two authors independently examine the analytical intent and interaction requirements of all Themes. LLMs assist with semantic expansion and template preparation, but Themes are finalized through human review. Once a Theme is validated, the semantic and generation requirements are fully specified. Package validation is primarily deterministic and code-based, with rule-based checks enforcing cross-component and Theme consistency. Once a Package is validated, Phase II programmatically instantiates Cases and Items under these validated specifications. Automated item-level checks and the final audit provide additional quality control before release.

\begin{figure*}[t]
  \centering
  \includegraphics[width=\linewidth, alt={Dataset Overview}]{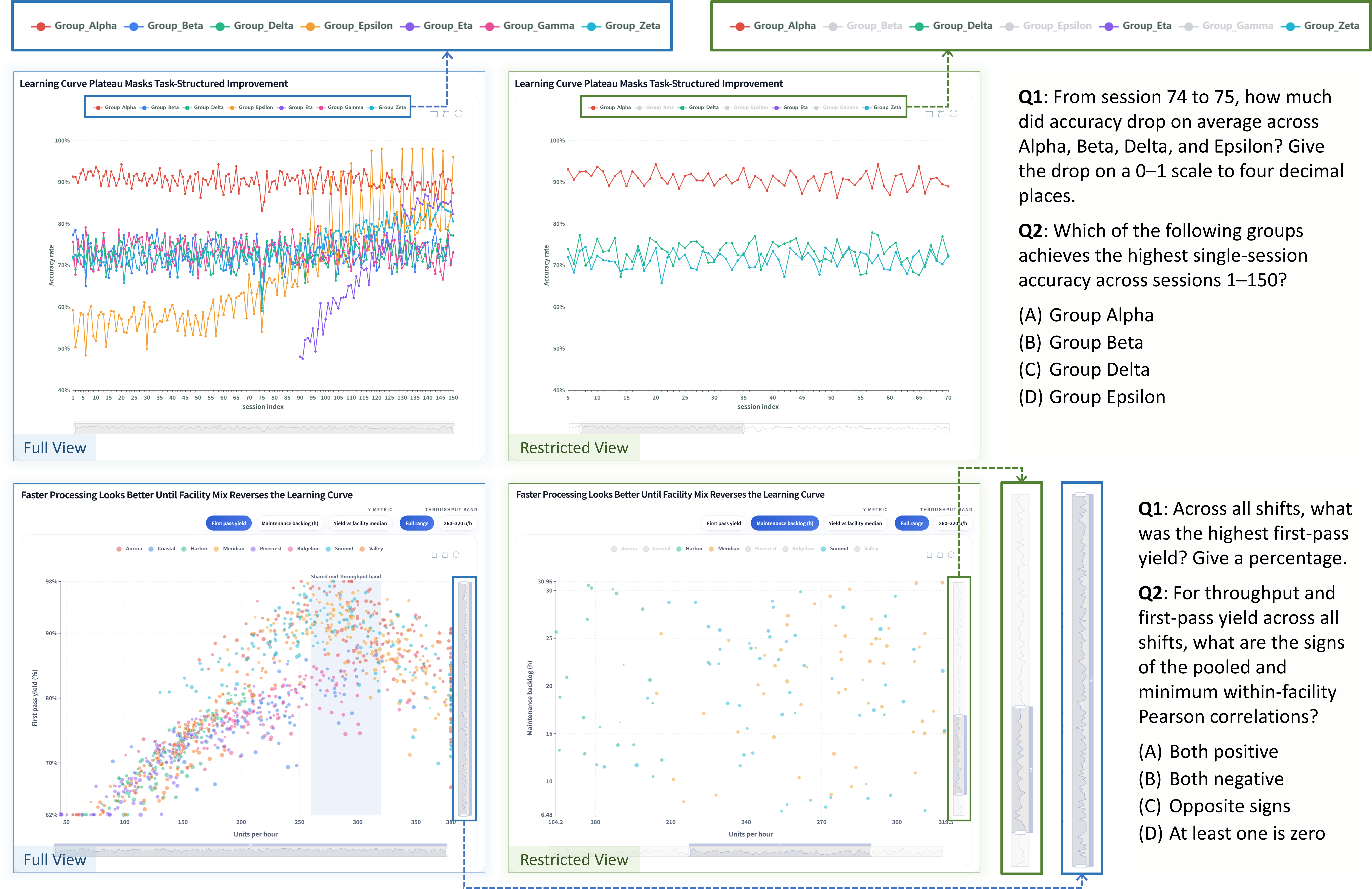}
  \abovecaptionskip=5pt
  \caption{Representative \dataset{} Cases under paired initial-state configurations, together with illustrative questions. Each pair shares the Case data, selected layout, available interactions, grounded questions, and reference answers; each state-question pairing defines an independent Item evaluated in a separate run.}
  \label{fig:dataset_overview}
  \vspace{-10pt}
\end{figure*}

\subsection{Package Construction}

\subsubsection{Semantic Design and Review}

\textbf{Semantic design} anchors the construction pipeline. Before any concrete data are instantiated, it defines the analytical intent, interaction requirements, and data patterns of each target chart setting. Each Theme begins from a compatible chart--action--intent combination in Section~\ref{sec:design_space}.

For example, a \texttt{Supplier} Theme uses a bar chart to compare suppliers across multiple service lanes. In the default aggregated view, \texttt{Supplier K} has the highest accepted volume and therefore appears to be the strongest supplier. However, this advantage is largely driven by high-volume standard lanes. After filtering to rush-order lanes and switching the metric from accepted units to acceptance rate, \texttt{Supplier K} falls near the bottom of the ranking, while \texttt{Supplier D} becomes one of the most reliable suppliers. The Theme therefore captures a contrast between aggregate capacity and reliability under operational pressure that is revealed through interaction.

More generally, a Theme provides the domain background, the central analytical challenge, and the core analytical pattern to be reflected in the chart, without determining concrete values, visual layouts, or instantiated questions. It specifies the topic and variable roles, together with a plausible default impression, the hidden structure that changes this interpretation, and the interaction needed to expose that structure. These semantic requirements guide the template construction and Package assembly described in the following sections.

\textbf{Human review.} We initially construct 84 Themes, all of which are independently reviewed by two authors. Before the formal review, the two reviewers jointly examine three Themes from different chart types to calibrate and agree on the review criteria. 
The review considers four dimensions: \emph{Theme plausibility}, whether the analytical scenario and variable relationships are coherent; \emph{chart appropriateness}, whether the selected chart can appropriately represent the intended analytical pattern; \emph{analytical relevance}, whether the hidden structure leads to a meaningful change in interpretation; and \emph{interaction contribution and executability}, whether interaction materially contributes to resolving the intended analytical task and can be executed to reveal or isolate the relevant evidence.

Among the 84 Themes, the adjudicated decisions were \emph{accept} for 72 (85.7\%), \emph{revise} for 11 (13.1\%), and \emph{reject} for one (1.2\%). Before adjudication, the two reviewers agreed on 79 Themes (94.0\%), corresponding to Cohen's $\kappa=0.73$; the five disagreements were resolved through discussion. The audit therefore led to revision or rewriting of 12 Themes (14.3\%). After revision and re-review, all 84 Themes were retained in the final collection.

\subsubsection{Template Construction}

After the Themes are reviewed, the pipeline translates their semantic specifications into reusable generation templates that support later data synthesis, chart realization, and QA instantiation. This template layer preserves the analytical intent defined by the Theme while separating it from concrete data values and executable instances.

We construct three coordinated template families. \textbf{Data templates} specify field roles, value ranges, categorical domains, generation mechanisms, and relational or rank constraints, together with the aspects that may vary across data instantiations while preserving the intended analytical pattern. \textbf{Chart and interaction templates} organize chart encodings, layout candidates, interaction definitions, visible controls, and tooltip content for later rendering. \textbf{Question and answer templates} specify the intended question focus, required evidence and interaction conditions, answer format, question type, and executable rules for computing reference answers from instantiated data.

Because the three template families are derived from the same Theme, data generation, chart behavior, and QA construction remain aligned before any concrete Case is instantiated. The templates therefore provide reusable specifications that can support multiple downstream realizations while preserving the analytical intent.

\subsubsection{Package Assembly and Validation}

We integrate three template families into a Package by linking shared fields, references, and constraints. This alignment ensures that data generation, chart behavior, interaction logic, and QA construction consistently implement the source Theme before large-scale instantiation.

Package validation is primarily deterministic and code-based. Rule-based checks verify that all required components, fields, and schemas are present. They also ensure that field references and constraints are consistent across the data, chart, interaction, and QA specifications. In addition, they confirm that the assembled Package does not conflict with its source Theme. An LLM-based check provides supplementary feedback on semantic consistency, but Package-level decisions rely on the deterministic checks. In the initial validation, 79 Packages passed without revision, five required revisions, and none were rejected. Rechecking with the same rules yielded 84 validated Packages.

\subsection{Dataset Instantiation}

\subsubsection{Case Construction}

Once a Package is finalized, the pipeline instantiates concrete data under the field constraints, analytical patterns, and value ranges defined by the Package. In contrast to the preceding LLM-assisted stages, this step is primarily programmatic based on the template in the Package. First, a data seed determines the concrete values. Then, the instantiated data are mapped to a selected layout that specifies axes, series, legends, controls, tooltips, and interaction handlers.

Controlled variations in values and layout increase instance diversity while preserving the analytical pattern specified by the Package. Question and answer templates are instantiated against the same records: question variables are bound to concrete entities, categories, metrics, and values, and reference answers are computed by executable rules. The resulting data, layout, chart and interaction configuration, and grounded QA set together form a Case. Across the 84 validated Packages, 730 Cases retain Items after final validation.
In the \texttt{Supplier} example, a data seed generates a grouped-bar Case preserving the intended reversal between aggregate accepted volume and rush-order acceptance rate, with the reference answer computed directly from the instantiated data.

\subsubsection{Item Construction and Validation}

Each Case is rendered under two predefined initial-state conditions: full view and restricted view. The two conditions share the same data, layout configuration, questions, and reference answers. They differ in their initial display and control configurations, such as visible series, active metric, filter, sorting, or zoom range.

Each state-specific realization is implemented as an executable interactive chart in Apache ECharts~\cite{liEChartsDeclarativeFramework2018} and paired with a set of grounded QA pairs. An Item pairs one of these QA pairs with the corresponding state-specific executable chart and is therefore the final evaluation unit of \dataset{}, rather than a QA record alone.
With 730 Cases and two initial states per Case, the release contains 1,460 executable chart instances. The final release contains 4,908 Items, each evaluated in an independent run without shared interaction history.

Before release, automated checks cover four categories: file and schema integrity, answer recomputation, rendering and initial-state fidelity, and interaction operability. These checks assess whether each validated Package has been faithfully instantiated. Semantic plausibility and intended interaction requirements are assessed during Theme review, while Package validation checks whether these requirements are consistently operationalized. Final review combined LLM screening of the instantiated QA pool with human confirmation. It identified mismatches between questions and their corresponding charts, such as series specified in a Package but missing after chart instantiation. The affected 312 of 5,220 candidate Items (6.0\%) were removed, leaving 4,908 Items across the same 84 Packages.

\subsection{InterChartQA Composition}

The current release of \dataset{} spans 12 chart types, 84 reviewed Themes, 84 validated Packages, and 730 Cases. Each Case is realized under two initial states, yielding 1,460 state-specific executable charts. The final release contains 4,908 Items, corresponding to an average of 3.36 questions per chart realization. Table~\ref{tab:dataset-composition} reports chart-family distributions; Figure~\ref{fig:dataset_overview} shows Cases under different initial states.

\begin{table}[t]
  \centering
  \caption{Composition of \dataset{} by chart type. A Case is one seed-layout realization rendered under two initial states, and each Item pairs one state-specific executable chart with one grounded QA pair.}
  \label{tab:dataset-composition}
  \footnotesize
  \renewcommand{\arraystretch}{1.08}
  \begin{tabular}{lrrrr}
    \toprule
    Chart Type & Packages & Cases & Items & Items (\%) \\
    \midrule
    Scatter plots        & 10 & 100 &   696 &  14.18\% \\
    Line charts          & 10 & 100 &   690 &  14.06\% \\
    Stacked area charts  & 10 &  99 &   618 &  12.59\% \\
    Bar charts           & 10 &  80 &   570 &  11.61\% \\
    Box plots            & 10 &  80 &   556 &  11.33\% \\
    Parallel coordinates & 10 &  80 &   546 &  11.12\% \\
    Funnel charts        &  4 &  32 &   224 &   4.56\% \\
    Pie charts           &  4 &  32 &   224 &   4.56\% \\
    Treemaps             &  4 &  32 &   224 &   4.56\% \\
    Sankey diagrams      &  4 &  32 &   210 &   4.28\% \\
    Heatmaps             &  4 &  31 &   188 &   3.83\% \\
    Calendar charts      &  4 &  32 &   162 &   3.30\% \\
    \midrule
    Total                & 84 & 730 & 4,908 & 100.00\% \\
    \bottomrule
  \end{tabular}
  \vspace{-10pt}
\end{table}

By question category, the released benchmark contains 1,134 RLA Items (23.1\%), 1,634 CPA Items (33.3\%), and 2,140 VDR Items (43.6\%).
The Case distribution is intentionally nonuniform because the number of supported layout and style variants differs by chart family. Line, scatter, and stacked-area charts support up to ten variants per Package, including two marker-shape variants, whereas the other released chart types support up to eight.
The number of retained Cases and Items varies slightly after final validation, yielding 730 Cases and 4,908 Items in total.

\section{Evaluation Protocol}
\label{sec:evaluation_protocol}

\begin{figure}[t]
  \centering
  \includegraphics[width=\columnwidth, alt={Evaluation Protocol}]{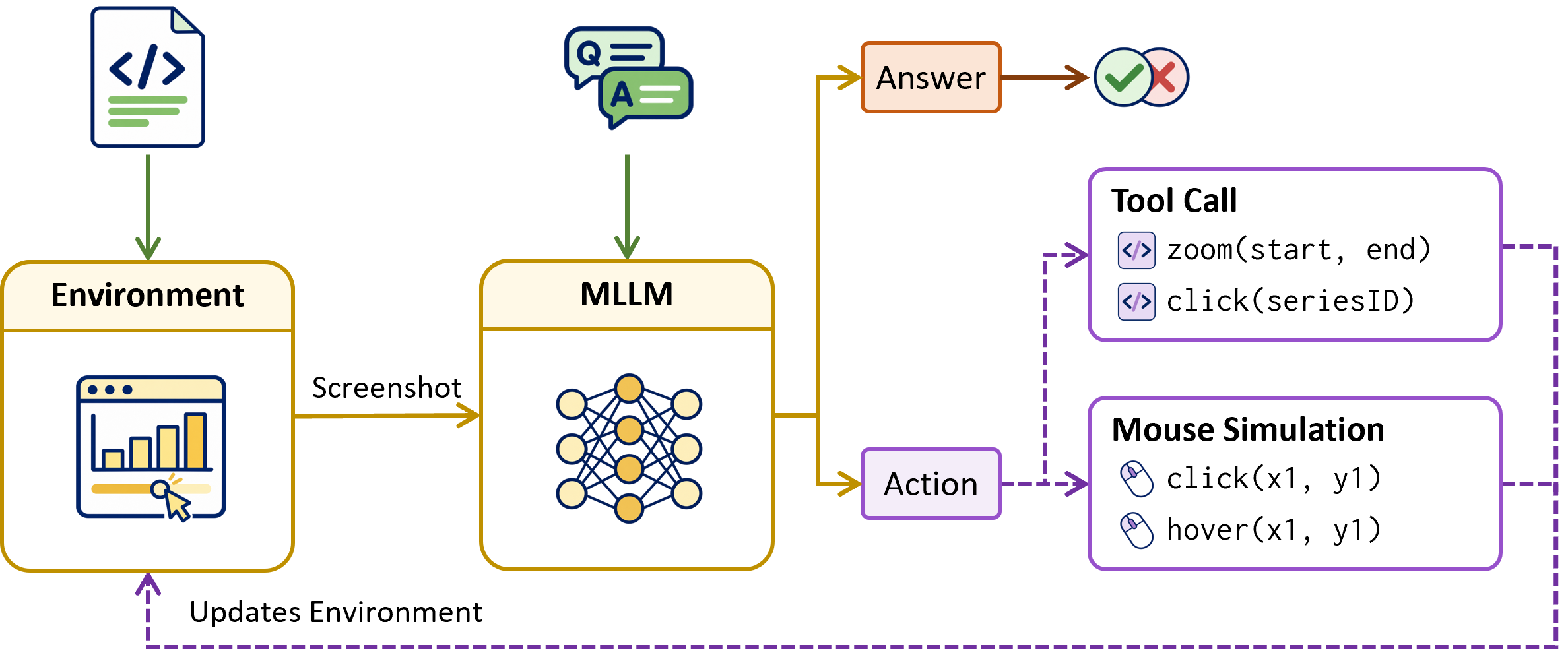}
  \abovecaptionskip=5pt
  \caption{Execution-based evaluation protocol of \dataset{}. The model receives the question and current chart screenshot, then interacts with the chart or submits an answer. Each run uses either the structured tool-calling pathway or the coordinate-based mouse-simulation pathway. Reference answers are used only for scoring.}
  \label{fig:eval-protocol}
  \vspace{-10pt}
\end{figure}

We evaluate \dataset{} in a controlled browser environment implemented with Playwright~\cite{microsoftPlaywright}, a browser automation framework that enables programmatic webpage rendering and simulated user interactions. Figure~\ref{fig:eval-protocol} provides an overview of the evaluation protocol. Each Item is evaluated using a single interactive HTML chart page implemented in ECharts~\cite{liEChartsDeclarativeFramework2018}. To ensure a consistent interaction setting, the chart page is rendered in a standardized viewport. During evaluation, the framework maintains a complete interaction record, including screenshots, model outputs, tool execution feedback, and interaction logs. Final submitted answers are scored automatically, while the full interaction record is retained for later inspection and analysis and is not used in scoring. The protocol covers single-chart interaction, excluding broader web navigation and cross-page operations.

\subsection{Evaluation Loop}

Each Item in \dataset{} is evaluated in a separate run. Initially, the model receives a screenshot of the chart in its initial state with a prompt containing the task instructions and the target question. Each run allows a fixed interaction budget. At each turn, the model may either call the \texttt{give\_answer} tool to submit its final answer or request another interaction. At most one tool call is executed per turn.

If the model requests another interaction, the framework executes the corresponding action in the browser, returns execution feedback, captures a new screenshot, and proceeds to the next turn. In subsequent turns, the model receives updated chart screenshots together with the accumulated textual interaction history. To limit visual context length, only the three most recent screenshots are retained in the model context, while the textual interaction history is preserved in full.

A run ends upon answer submission, budget exhaustion, or an API request or tool-call parsing failure. Invalid actions do not terminate the run: once a tool call is decoded into a structured call, the evaluation framework returns execution feedback for missing or invalid arguments or unmatched targets and continues within the remaining budget. By contrast, an API error or unparseable JSON tool-call payload terminates the run immediately. This design prevents isolated execution errors from terminating the run and preserves the full interaction trace for later analysis.

\subsection{Interaction Pathways}
\label{sec:interaction_pathways}

We compare two interaction pathways under the same evaluation setting. Both pathways share the same chart environment, visual observation setting, turn budget, and answer submission mechanism. They differ only in the interaction interface available to the model. Note that a shared turn limit caps model--environment exchanges rather than enforcing equal low-level action costs across interfaces.

In the \textbf{structured tool-calling pathway}, the model is provided with interaction tools corresponding to the five action categories defined in the design space: \texttt{hover}, \texttt{click}, \texttt{zoom}, \texttt{brush}, and \texttt{drag}. The full tool set is exposed for every chart instance, meaning some tools may be irrelevant or inapplicable to a given chart. We expose the same tool set to all chart instances rather than filtering tools case by case. This avoids revealing chart-specific interaction affordances through the interface itself and requires the model to infer which actions are applicable under the current chart state and task.

In the \textbf{coordinate-based mouse-simulation pathway}, the model interacts through coordinate-based mouse actions. These actions require the model to specify explicit screen coordinates for each step, placing greater demands on spatial grounding than the abstract interaction interface of the structured tool-calling pathway.

As illustrated in Figure~\ref{fig:teaser}B--C, this distinction changes what the model must specify at each turn on the same Item: the structured tool-calling pathway identifies targets semantically by control label or series index, whereas the mouse-simulation pathway must localize targets to explicit pixel coordinates such as \texttt{(415, 110)} in the viewport.

\begin{table*}[t]
  \centering
  \caption{
    Performance of six MLLMs across interaction pathways, initial states, and analytical categories.
    Tool and Mouse denote the structured tool-calling and coordinate-based mouse-simulation pathways.
    Submit: answer submission rate; Acc.: accuracy over all evaluated Items; Turns: mean model turns per run.
    The Full and Restr. columns report accuracy under full view and restricted view.
    RLA: Retrieval and Local Analysis; CPA: Comparison and Pattern Analysis; VDR: Verification and Derived Reasoning.
    Bold indicates the highest accuracy in each column.
  }
  \label{tab:overall_performance}
  \footnotesize
  \renewcommand{\arraystretch}{1.15}
  \setlength{\tabcolsep}{3pt}
  \begin{tabular}{@{\hspace{5pt}}l@{\hspace{8pt}}l@{\hspace{6pt}}|@{\hspace{6pt}}ccc@{\hspace{6pt}}|@{\hspace{6pt}}cc@{\hspace{6pt}}|@{\hspace{6pt}}cc@{\hspace{6pt}}|@{\hspace{6pt}}cc@{\hspace{6pt}}|@{\hspace{6pt}}cc@{\hspace{5pt}}}
    \toprule
    \multirow{2}{*}{Model}
      & \multirow{2}{*}{Pathway}
      & \multicolumn{3}{c@{\hspace{6pt}}|@{\hspace{6pt}}}{Overall}
      & \multicolumn{2}{c@{\hspace{6pt}}|@{\hspace{6pt}}}{Initial State}
      & \multicolumn{2}{c@{\hspace{6pt}}|@{\hspace{6pt}}}{RLA}
      & \multicolumn{2}{c@{\hspace{6pt}}|@{\hspace{6pt}}}{CPA}
      & \multicolumn{2}{c@{\hspace{5pt}}}{VDR} \\
      & & Submit (\%) & Acc. (\%) & Turns
      & Full (\%) & Restr. (\%)
      & Acc. (\%) & Turns
      & Acc. (\%) & Turns
      & Acc. (\%) & Turns \\
    \midrule
    \multirow{2}{*}{GPT-5.4}
      & Tool  &  99.92 &          40.75 &   6.85 &         45.07  &         36.43  &          30.78 &   6.95 &           33.72 &   7.86 &           51.40 &   6.03 \\
      & Mouse &  99.76 &          36.47 &   4.29 &         42.22  &         30.73  &          29.10 &   4.34 &           30.91 &   4.81 &           44.63 &   3.85 \\
    \midrule
    \multirow{2}{*}{Gemini 3.1 Pro}
      & Tool  &  99.98 & \textbf{44.82} &   5.01 & \textbf{49.39} & \textbf{40.26} & \textbf{34.92} &   6.09 &           36.29 &   5.52 &  \textbf{56.59} &   4.06 \\
      & Mouse & 100.00 &          36.12 &   5.50 &         41.61  &         30.64  &          26.10 &   6.08 &           29.50 &   6.19 &           46.50 &   4.66 \\
    \midrule
    \multirow{2}{*}{Kimi K2.6}
      & Tool  &  69.48 &          37.25 &  11.74 &         40.67  &         33.82  &          26.63 &  11.65 &           29.74 &  12.49 &           48.60 &  11.22 \\
      & Mouse &  48.08 &          24.21 &  10.97 &         28.04  &         20.37  &          20.37 &  11.16 &           18.24 &  11.52 &           30.79 &  10.45 \\
    \midrule
    \multirow{2}{*}{MiMo V2.5}
      & Tool  &  82.95 &          42.69 &  10.70 &         48.49  &         36.88  &          34.39 &  10.99 &  \textbf{36.47} &  11.35 &           51.82 &  10.06 \\
      & Mouse &  78.93 &          38.65 &  11.52 &         43.64  &         33.66  &          28.84 &  11.65 &           33.72 &  12.16 &           47.62 &  10.96 \\
    \midrule
    \multirow{2}{*}{Qwen3.5-Plus}
      & Tool  &  88.75 &          39.28 &   9.95 &         43.36  &         35.21  &          28.92 &  10.44 &           31.03 &  10.87 &           51.07 &   9.00 \\
      & Mouse &  67.87 &          27.28 &  11.08 &         32.27  &         22.29  &          22.05 &  10.69 &           21.18 &  11.67 &           34.72 &  10.84 \\
    \midrule
    \multirow{2}{*}{Qwen3.5-35B-A3B}
      & Tool  &  81.09 &          32.27 &   9.46 &         35.49  &         29.05  &          24.07 &   9.54 &           27.48 &  10.28 &           40.28 &   8.78 \\
      & Mouse &  57.23 &          22.13 &   5.03 &         27.26  &         16.99  &          18.17 &   5.40 &           18.60 &   5.56 &           26.92 &   4.42 \\
    \bottomrule
  \end{tabular}
  \vspace{-10pt}
\end{table*}

\subsection{Answer Scoring}

Automatic scoring is based on the final submitted answer. Once the model calls the \texttt{give\_answer} tool, the framework compares the submitted answer against the reference answer. Model reasoning traces and plain-text replies without \texttt{give\_answer} are recorded for analysis but are not used in scoring.

Before answer comparison, the evaluator trims surrounding whitespace and lowercases text.
Runs that do not invoke the \texttt{give\_answer} tool within the turn budget are treated as incorrect.

\section{Benchmark Results and Analysis}
\label{sec:results}

\subsection{Experimental Setup}

To evaluate the interaction-driven analysis capabilities of multimodal models, we execute all 4,908 released Items in a unified browser environment. All chart pages are rendered in a \(1200 \times 1000\) viewport. Each run has a maximum interaction budget of 15 turns, and a run that does not submit a final answer within this budget is counted as incorrect.

We evaluate six MLLMs: GPT-5.4~\cite{openai2026gpt54}, Gemini 3.1 Pro~\cite{googledeepmind2026gemini31pro}, Kimi K2.6~\cite{moonshot2026kimik26}, MiMo V2.5~\cite{xiaomi2026mimov25}, Qwen3.5-Plus~\cite{qwenteam2026qwen35}, and Qwen3.5-35B-A3B~\cite{qwenteam2026qwen35}. The selected models cover proprietary and open-weight systems at different scales. Each model is evaluated on all released Items under both the structured tool-calling and coordinate-based mouse-simulation pathways, resulting in 12 model--pathway settings and 58,896 interactive runs.

\subsection{Overall Performance}

Table~\ref{tab:overall_performance} summarizes all 12 interactive evaluation settings. Gemini 3.1 Pro achieves the highest accuracy under structured tool calling at 44.82\%, whereas MiMo V2.5 achieves the highest mouse-simulation accuracy at 38.65\%. Overall accuracy remains below 50\% across all settings, indicating substantial remaining difficulty even under the abstract tool interface.

Answer submission varies substantially across models. GPT-5.4 and Gemini 3.1 Pro submit answers in nearly all runs under both pathways. MiMo V2.5 also maintains relatively high submission rates, whereas Kimi K2.6, Qwen3.5-Plus, and Qwen3.5-35B-A3B show larger decreases under mouse simulation. These results show that performance differences arise from both the ability to complete the interaction process within the 15-turn budget and the accuracy of the submitted answer.

A consistent pathway effect appears across all six models. Structured tool calling outperforms mouse simulation by 4.03 to 13.04 percentage points in overall accuracy. The smallest gap appears for MiMo V2.5, which also achieves the strongest mouse-simulation result, whereas the largest gaps appear for Kimi K2.6 and Qwen3.5-Plus. Because non-submissions are scored as incorrect, these end-to-end gaps reflect both answer correctness and task completion under each interface. Alongside differences in argument formatting and per-action turn costs, operating through a coordinate-based interface introduces substantial execution difficulty beyond selecting and reasoning over semantic interaction actions.

\subsection{Interaction Process Analysis}

Beyond final accuracy, the benchmark also reveals clear differences in how models use the interaction budget. 
Of the 29,448 runs per pathway, 3,820 tool-calling runs (12.97\%) and 7,270 mouse-simulation runs (24.69\%) end without an answer submission: 3 and 2,319 terminate early before Turn~15, whereas the remaining 3,817 and 4,951 exhaust all 15 turns without submitting. These outcomes distinguish early endings from runs that reach the turn cap.

Error logs show that 2,312 of the 2,322 early terminations resulted from malformed JSON tool calls (all 3 in tool calling and 2,309 in mouse simulation). Excluding any model--Item pair with an early termination in either pathway leaves 27,126 of 29,448 pairs, on which structured tool calling still leads mouse simulation by 6.85 percentage points (40.30\% vs.\ 33.45\%, down from 8.70 across all runs). Structured tool calling remains higher for all six models, though Qwen3.5-35B-A3B's gap narrows from 10.15 to 2.63 percentage points after excluding its 1,452 mouse and 1 tool early terminations.

Qwen3.5-35B-A3B illustrates why shorter runs do not necessarily indicate more successful interaction. Its mouse-simulation runs average 5.03 turns, compared with 9.46 under structured tool calling, while the submission rate falls from 81.09\% to 57.23\%. Because 1,418 of its 1,452 early mouse terminations occur on Turn~1 (raising the mean to 6.70 turns once early terminations are excluded), this shorter average reflects immediate interruption rather than faster completion.

A different pattern appears for GPT-5.4 and Gemini 3.1 Pro. Their submission rates range from 99.76\% to 100.00\% across the two pathways, but their accuracies range from 36.12\% to 44.82\%. Most errors in these settings occur despite a final answer being submitted. Distinguishing incorrect submissions from runs without submission provides a more informative account of model behavior than interpreting final accuracy or mean turns in isolation.

\subsection{Question-Category and Initial-State Effects}

Performance varies across the three question categories. VDR achieves the highest accuracy in all 12 model--pathway settings, ranging from 26.92\% to 56.59\%. By comparison, RLA ranges from 18.17\% to 34.92\%, and CPA ranges from 18.24\% to 36.47\%. RLA and CPA thus have lower accuracy across all evaluated settings.

RLA questions emphasize value retrieval, extrema, and local inspection, whereas CPA questions emphasize cross-entity comparison, trends, window-based analysis, and patterns. Both require models to reach the relevant chart state and accurately read the updated view. VDR includes more claim verification, reversal detection, and derived reasoning. Once the relevant chart state is reached, some of these questions lead to a comparatively direct final judgment; together with the higher proportion of multiple-choice Items in VDR (75.23\%), this may partly explain their higher accuracy.

Initial state has a consistent effect on overall accuracy across models. Table~\ref{tab:overall_performance} compares the full view and restricted view conditions. Accuracy under restricted view is lower in all 12 model--pathway settings, with decreases ranging from 6.44 to 11.61 percentage points. The average decrease is 8.47 percentage points under structured tool calling and 10.06 under mouse simulation. At the Item level, a predefined initial configuration can add recovery steps, reduce distraction, or partly complete an operation relevant to the question.
The effect also appears across all three question categories. Averaged over models and pathways, accuracy under restricted view is lower by 10.29 percentage points for RLA, 9.20 for CPA, and 8.77 for VDR. The larger difference for RLA is consistent with its emphasis on precise local value retrieval.

\subsection{Chart-Family Patterns and Representative Failures}

\begin{table}[t]
  \centering
  \caption{
    Chart type accuracy (\%) for each model, averaged across the structured tool-calling and coordinate-based mouse-simulation pathways.
    Average is the mean across the six models. Bold indicates the highest accuracy within each chart type.
    Qwen Plus: Qwen3.5-Plus; Qwen 35B: Qwen3.5-35B-A3B.
  }
  \label{tab:chart_type_patterns}
  \footnotesize
  \renewcommand{\arraystretch}{1.08}
  \setlength{\tabcolsep}{0pt}
  \begin{tabular}{@{\hspace{4pt}}>{\raggedright\arraybackslash}m{48pt}*{7}{>{\centering\arraybackslash}m{28pt}}@{\hspace{4pt}}}
    \toprule
    \makecell[l]{Chart\\Type} 
    & \makecell{GPT\\5.4}
    & \makecell{Gemini\\3.1 Pro}
    & \makecell{Kimi\\K2.6}
    & \makecell{MiMo\\V2.5} 
    & \makecell{Qwen\\Plus}
    & \makecell{Qwen\\35B}
    & Average \\
    \midrule
    Bar          &         41.14  & \textbf{45.96} & 27.63 &         37.81  & 32.46 & 25.53 & 35.09 \\
    Box          & \textbf{40.56} &         35.52  & 28.87 &         39.84  & 35.07 & 28.24 & 34.68 \\
    Calendar     &         34.88  &         41.36  & 27.78 & \textbf{50.93} & 39.51 & 29.01 & 37.24 \\
    Funnel       & \textbf{29.46} &         25.89  & 19.20 &         27.23  & 27.23 & 20.54 & 24.93 \\
    Heatmap      &         25.27  &         25.53  & 23.40 & \textbf{35.11} & 23.40 & 20.48 & 25.53 \\
    Line         &         41.16  &         45.36  & 37.61 & \textbf{45.43} & 36.01 & 30.29 & 39.31 \\
    Parallel     &         42.31  & \textbf{46.52} & 37.09 &         43.50  & 36.72 & 32.69 & 39.80 \\
    Pie          &         35.04  &         33.48  & 21.21 & \textbf{39.29} & 25.67 & 15.85 & 28.42 \\
    Sankey       &         35.71  &         31.19  & 26.67 & \textbf{39.52} & 25.00 & 23.81 & 30.32 \\
    Scatter      &         40.59  & \textbf{42.82} & 35.63 &         38.86  & 35.63 & 29.67 & 37.20 \\
    Stacked Area &         39.72  &         43.77  & 33.25 & \textbf{46.52} & 35.84 & 30.10 & 38.20 \\
    Treemap      &         30.58  & \textbf{34.82} & 17.41 &         31.03  & 25.00 & 15.85 & 25.78 \\
    \bottomrule
  \end{tabular}
  \vspace{-10pt}
\end{table}

Table~\ref{tab:chart_type_patterns} summarizes chart-family accuracy for each model, averaged across the two pathways. Chart type performance varies substantially across the six models. Parallel coordinates and line charts achieve the highest average accuracies at 39.80\% and 39.31\%, followed by stacked area charts at 38.20\%. Funnel charts, heatmaps, and treemaps have the lowest averages at 24.93\%, 25.53\%, and 25.78\%, respectively. Accuracy appears to depend largely on whether the post-interaction view remains easy to read and whether the needed chart details can be found without excessive search. This is also consistent with the results above, which show that many failures appear after the chart state has changed.

Across the recorded interaction traces, we observe three representative failure types.
The first is budget exhaustion, where the interaction continues without reaching a final answer in time.
The second is protocol or argument error, covering unparseable JSON outputs that terminate a run as well as decoded calls with missing or mistyped arguments that receive execution feedback without ending the run (of the 5,430 such warnings across mouse-simulation runs, all 5,288 that occurred before Turn~15 continued to the next turn).
The third is interaction or state judgment error, where the model either fails to choose the needed interaction or continues reasoning on an unchanged or incorrect chart state.

\subsection{Additional Controls and Human Reference}

\begin{table}[t]
  \centering
  \caption{
    Human reference alongside the highest-accuracy model in each pathway.
    Human results aggregate 560 responses across 140 sampled Items; Gemini and MiMo list the benchmark results of Gemini 3.1 Pro (Tool) and MiMo V2.5 (Mouse) from Table~\ref{tab:overall_performance}.
    Acc.: accuracy (\%); Turns: mean recorded turns.
    RLA, CPA, and VDR denote the analytical categories used in Table~\ref{tab:overall_performance}.
  }
  \label{tab:human_reference}
  \footnotesize
  \renewcommand{\arraystretch}{1.12}
  \setlength{\tabcolsep}{4pt}
  \begin{tabular}{l|cc|cc|cc|cc}
    \toprule
    \multirow{2}{*}{Approach}
      & \multicolumn{2}{c|}{Overall}
      & \multicolumn{2}{c|}{RLA}
      & \multicolumn{2}{c|}{CPA}
      & \multicolumn{2}{c}{VDR} \\
      & Acc. & Turns
      & Acc. & Turns
      & Acc. & Turns
      & Acc. & Turns \\
    \midrule
    Human
      & 81.07 & 7.08
      & 80.00 & 6.86
      & 75.51 & 7.45
      & 87.25 & 6.90 \\
    Gemini
      & 44.82 & 5.01
      & 34.92 & 6.09
      & 36.29 & 5.52
      & 56.59 & 4.06 \\
    MiMo
      & 38.65 & 11.52
      & 28.84 & 11.65
      & 33.72 & 12.16
      & 47.62 & 10.96 \\
    \bottomrule
  \end{tabular}
  \vspace{-10pt}
\end{table}

To provide a reference for direct chart reading, we additionally evaluate 636 Items that can be answered correctly without interaction. These Items are tested under the same evaluation protocol, with 15 turns of interaction budget. Across the six models and two interaction pathways, accuracy on these Items ranges from 92.45\% to 97.01\%, with mean interaction turns between 1.00 and 2.19. The consistently high accuracy and short trajectories show that current models can handle questions whose relevant evidence is directly visible in the initial chart state.

As an initial-view answering control, we evaluate MiMo V2.5 under a strict single-turn condition on all 4,908 Items. The model receives only the initial chart screenshot and the question and must submit an answer without interacting with the chart. It achieves 20.88\% accuracy, compared with 42.69\% under structured tool calling and 38.65\% under mouse simulation. Under the full and restricted initial states, single-turn accuracy is 24.65\% and 17.11\%, respectively. 
The single-turn setting produces 3,469 answer submissions (70.68\%), reaching 29.55\% accuracy (1,025/3,469) among submitted answers, with the remaining 1,439 non-submissions counted as incorrect; 397 (27.6\%) of these non-submissions explicitly stated in their text replies that required evidence was unavailable without interaction. Notably, multiple-choice Items (52.81\% of the benchmark) account for 79.02\% of single-turn correct answers (810/1,025; 31.25\% accuracy), whereas accuracy on open-ended Items without options drops to 9.28\% (215/2,316). On the 1,116 VDR Items with four explicit choices (A--D; 25\% uniform-guessing baseline), MiMo V2.5 scores 29.48\% overall (44.22\% among submissions), versus 58.69\% and 55.65\% in the two interactive pathways.

We further conduct a human reference study with eight participants on 140 sampled Items covering all 12 chart types. The Items are divided into two complementary subsets of 70 Items, with four participants completing each subset. Each Item therefore receives four human responses, yielding 560 responses in total. Under the same executable environment and 15-turn budget, participants achieve 81.07\% accuracy, with an average of 7.08 interaction turns and 55.09 seconds per Item (Table~\ref{tab:human_reference}), providing a practical reference for interpreting the remaining performance gap of current models. In addition, two authors independently inspected the initial screenshots of all 140 Items and verified that none contained sufficient static evidence to answer reliably. Together with the single-turn control, these checks show a substantial gap between static initial-view answering and multi-turn interactive analysis.

\section{Discussion and Conclusion}

In this paper, we introduce \dataset{}, an execution-based benchmark and evaluation framework for interactive chart analysis. \dataset{} extends chart evaluation beyond static inputs by requiring models to interact with executable charts, track view changes, and answer questions grounded in updated chart states. Our results confirm that interaction-driven chart analysis poses challenges distinct from static chart understanding, and that current multimodal large language models still have substantial room for improvement in this direction. We hope \dataset{} provides a useful foundation for future research on building models capable of autonomous interactive data exploration.

\vspace{1.2mm}\noindent\textbf{Interaction as a distinct evaluation target.} Our results show that current multimodal large language models already perform strongly when the required information is visible in the initial chart view, but become much less reliable once successful answering depends on interaction and subsequent reasoning over updated views. Current models are not failing simply because they cannot recognize charts; they are failing because they cannot yet use interaction to reach and read the right chart state reliably. This gap suggests that interaction-driven chart analysis constitutes a distinct evaluation target that cannot be addressed by improving static chart reading alone.

\vspace{1.2mm}\noindent\textbf{Interaction understanding as a coordinated process.} The contrast between the structured tool-calling pathway and the mouse-simulation pathway further indicates that interaction understanding is not a single capability but a coordinated process involving action choice, chart-state reasoning, and spatial grounding. Because mouse simulation requires explicit screen coordinates, spatial grounding is an important source of difficulty. The observed pathway gap also reflects differences in argument formatting, early terminations, and per-action turn costs. A model may identify the correct action to perform yet fail to execute it accurately on the rendered chart, indicating that action reasoning and spatial execution pose different challenges that merit separate evaluation.

\vspace{1.2mm}\noindent\textbf{Implications for future model development.} These findings point to several directions for improving model capabilities on interactive chart analysis. First, future progress will likely require training signals that go beyond static chart reading, such as interaction-aware training data that exposes models to the relationship between actions and resulting view changes. Second, evaluation that considers only the initial chart state or the final answer may miss important failure modes; finer-grained assessment over intermediate chart states could help identify where in the interaction process models break down. Third, the pathway differences suggest that evaluating and improving spatial grounding, interface compliance, and coordinate-level execution separately deserves attention alongside higher-level action reasoning.

\vspace{1.2mm}\noindent\textbf{Scope and design intent.} \dataset{} evaluates interaction-centered chart analysis under minimally guided settings. We use minimal prompts and avoid extra operational hints because the benchmark is intended to test whether models can determine when and how to interact without step-by-step operational guidance. This choice reflects how people typically explore interactive visualizations in practice: they decide how to inspect the chart on their own rather than following prescribed procedures. Our main contribution is to establish an interaction-centered automated framework for data generation and evaluation; the benchmark is not intended as a human-versus-model comparison study.

\vspace{1.2mm}\noindent\textbf{Limitations and future work.} \dataset{} has several limitations that point to future improvements. First, the current design space covers 12 chart types and 5 interaction actions, which represent common cases but do not exhaust the full range of chart forms and interaction techniques. Extending coverage to additional types and more complex interaction patterns is a natural next step. Second, the template-driven pipeline generates QA pairs programmatically, which ensures consistency but may not capture the full complexity of real-world analytical scenarios where interaction sequences are longer and more exploratory. Thus, expanding toward more open-ended, multi-step interaction chains would better reflect such settings. Third, beyond the single-chart scope, evaluating models in multi-view analytical environments and comparing minimally guided settings with more explicitly guided prompting regimes are also promising directions.

\bibliographystyle{IEEEtran}

\bibliography{ref}

\end{document}